\documentclass[preprint,12pt]{elsarticle}

\usepackage{amsmath,amssymb}
\usepackage{graphicx}
\usepackage{booktabs}
\usepackage{xcolor}
\usepackage{listings}
\usepackage{pgfplots}
\pgfplotsset{compat=1.18}
\usepackage[colorinlistoftodos,textsize=footnotesize]{todonotes}
\usepackage[colorlinks=true,linkcolor=blue!50!black,citecolor=green!40!black,urlcolor=blue!60!black]{hyperref}

\newcommand{\hydroff}{\texttt{hydroff}}
\newcommand{\dd}{\mathrm{d}}
\newcommand{\Gfree}{\Gamma_{\rm free}}

\newcommand{\EnuH}{33.38}
\newcommand{\EnuHe}{33.76}
\newcommand{\QH}{30.00}
\newcommand{\QHe}{32.83}
\newcommand{\RH}{1.216}
\newcommand{\RHe}{1.273}
\newcommand{\accTransitions}{4{,}960}

\newcommand{\benchmarkSeventeen}{1.48}
\newcommand{\benchmarkSeventeenDigits}{18}

\newcommand{\dewCircMinutes}{49}

\newcommand{\dewGeneralMinutes}{23}
\newcommand{\dewNsMinutes}{12}
\newcommand{\dewanganAgree}{17}
\newcommand{\dewanganBadN}{10}
\newcommand{\dewanganBadOurs}{$2.9248\times10^{-2}$}
\newcommand{\dewanganBadPrinted}{$2.295\times10^{-2}$}
\newcommand{\dewanganBadQ}{0.2}
\newcommand{\dewanganMaxN}{500}
\newcommand{\dewanganTotal}{18}
\newcommand{\digitsSlowdown}{61}
\newcommand{\envFlint}{0.9.0}
\newcommand{\envHydroff}{1.0.0}
\newcommand{\envPython}{3.12.3}
\newcommand{\faberCusp}{3.15}
\newcommand{\faberCuspEstimate}{3.17}

\newcommand{\faberFormulaTau}{38.9}
\newcommand{\faberOperator}{1.229}
\newcommand{\faberOurs}{$9.44\times10^{-11}$}
\newcommand{\faberOursScalar}{$8.16\times10^{-11}$}
\newcommand{\faberOursTau}{4.6}
\newcommand{\faberPrinted}{$2.74\times10^{-11}$}
\newcommand{\faberQeffect}{2.34}

\newcommand{\faberVariantTau}{15.7}
\newcommand{\fpCancelForty}{10^{20}}
\newcommand{\fpCancelHundred}{10^{27}}
\newcommand{\fpCases}{42}
\newcommand{\fpDigitsMax}{37}
\newcommand{\fpDigitsMin}{12}
\newcommand{\fpMildRange}{10^{4}$--$10^{5}}
\newcommand{\fpTableDigitsMax}{37}
\newcommand{\fpTableDigitsMin}{20}
\newcommand{\greubEstimate}{$5.15\times10^{-11}$}

\newcommand{\greubOurs}{$5.10\times10^{-11}$}
\newcommand{\greubQ}{38.61}
\newcommand{\greubRho}{1.00117}
\newcommand{\highnCases}{5}
\newcommand{\highnWorst}{$3\times10^{-40}$}

\newcommand{\qH}{33.84}
\newcommand{\qHe}{16.72}
\newcommand{\qHphys}{33.8}

\newcommand{\rateSixteenHe}{$10^{-80}$}

\newcommand{\rhoH}{1.2794}
\newcommand{\rhoHe}{1.3094}

\newcommand{\scalingCases}{80}
\newcommand{\scalingExponent}{3.3}
\newcommand{\scalingSmallestExp}{-1870}

\newcommand{\shareSixteenHe}{81}

\newcommand{\thesisPeak}{$(14,10)$}

\newcommand{\timeNmaxLast}{40}
\newcommand{\timeNmaxPrev}{30}
\newcommand{\timeRatioMatchedFirst}{54}
\newcommand{\timeRatioMatchedLast}{2.8}
\newcommand{\timeRatioMatchedPrev}{5.3}
\newcommand{\timeRatioMumuFirst}{17}

\newcommand{\worstMuMuPyOneSmallQ}{$10^{10}$}
\newcommand{\worstMuMuPyThreeSmallQ}{$10^{16}$}
\newcommand{\worstMuMuPyTwoSmallQ}{$10^{-4}$}

\newcounter{bla}

\journal{Computer Physics Communications}

\begin{document}

\begin{frontmatter}

\title{\hydroff: Exact evaluation of hydrogenic atomic form factors with unequal masses}

\author[inst]{Nuzhat Anjum\footnote{E-mail: nanjum@ualberta.ca}}
\author[inst]{Andrzej Czarnecki\footnote{E-mail: andrzejc@ualberta.ca}}
\author[inst]{Artem O. Davydov\footnote{E-mail: davydov@ualberta.ca}}
\author[inst]{Monica Figueroa\footnote{E-mail: mafiguer@ualberta.ca}}
\author[inst]{Ting Gao\footnote{E-mail: tgao7@ualberta.ca, Corresponding author}}
\author[inst2]{Mohammad Rashid Taher\footnote{E-mail: taherphysics@outlook.com}}
\address[inst]{Department of Physics, University of Alberta, Edmonton, AB, Canada T6G 2J1}
\address[inst2]{Shahjalal University of Science and Technology, Sylhet 3114, Bangladesh}

\begin{abstract}
We present \hydroff, a Python program for the bound--bound form factors $\langle n_2 l_2 m_2|e^{i\mathbf{q}\cdot\mathbf{r}}|n_1 l_1 m_1\rangle$ of hydrogen-like states with unequal Bohr radii, as when the orbiting particle changes in a weak decay. The program accepts arbitrarily large quantum
numbers and any momentum transfers, and supports the form factor for general direction of $\mathbf{q}$, as well as the same form factor with an extra momentum operator, $r^k$ (integer $k\ge-1$) or $p^2$ operator acting on one of the states. All sums are carried out in exact rational arithmetic, so the severe cancellation of the series at large principal quantum numbers costs no precision; a final evaluation in ball arithmetic gives every printed value a rigorous error bound, and exact zeros are proven. On the workload of earlier double-precision programs, \hydroff\ is of comparable speed for $n\approx30$--40, where they begin to fail, and it remains correct where they lose all accuracy; transitions with $n=300$ take seconds. As an application, we compute the decay rate for a bound pion decaying into a bound muon in hydrogen-like pionic helium and pionic hydrogen, and compare with earlier estimates.

\end{abstract}


\end{frontmatter}

{\bf PROGRAM SUMMARY}

\begin{small}
\noindent
{\em Program Title:} \hydroff \\
{\em CPC Library link to program files:} (to be added by Technical Editor) \\
{\em Developer's repository link:} \url{https://github.com/czar-group/hydroff}\\
\noindent{\em Code Ocean capsule:} (to be added by Technical Editor)\\
{\em Licensing provisions:} MIT \\
{\em Programming language:} Python ($\ge$ 3.11), with python-flint ($\ge$ 0.6) for FLINT and Arb \\
{\em Nature of problem:}
Hydrogenic form factors $F=\langle n_2l_2m_2;a_2|e^{i\mathbf q\cdot\mathbf r}|n_1l_1m_1;a_1\rangle$ describe
atomic transitions in collisions and the sudden change of an atom's state in a decay or a recoil. When
the orbiting particle changes, the initial and final Bohr radii $a_1$ and $a_2$ differ. The closed-form
expressions are alternating sums whose individual terms exceed the result by many orders of magnitude for large
principal quantum numbers or small momentum transfer, so that double-precision programs lose all
accuracy at moderate $n$, and a fixed higher precision gives no statement of the error. \\
{\em Solution method:}
After a partial-wave expansion, each radial integral is reduced to a finite sum of moments of the form
$\int_0^\infty r^{l+s+2}e^{-\delta r}j_l(qr)\,\dd r$, which are rational functions of the inputs and are
generated by an exact recurrence. For rational $\rho=a_2/a_1$ and $q$, every sum is evaluated in exact
rational arithmetic (FLINT), and each result is held in the exact form
$i^k\pi^{a/2}\rho^{b/2}\sum_d c_d\sqrt d$ with rational $c_d$ and square-free integer $d$. Only the final
evaluation of the square roots is approximate; it is done in ball arithmetic (Arb), with the precision
raised until the requested relative accuracy is proven. The same route gives the general-direction
expansion and the momentum, $r^k$ and $p^2$ form factors. \\
{\em Additional comments including restrictions and unusual features:}
There is no upper limit on the quantum numbers $n$; transitions with $n=300$ take seconds and a few hundred
megabytes. Exact zeros are reported as such. Inputs given as decimal strings are used as exact rationals. 
Results can be summed exactly over final states before rounding. Calculations are run from the Python
interface or from TOML configuration files, optionally in parallel over transitions.
\end{small}

\section{Introduction}
\label{sec:intro}

The form factor
\begin{equation}
F(\mathbf q)=\int \dd^3r\;\phi^*_{n_2l_2m_2}(\mathbf r;a_2)\,e^{i\mathbf q\cdot\mathbf r}\,\phi_{n_1l_1m_1}(\mathbf r;a_1)
\label{eq:def}
\end{equation}
between hydrogen-like states is one of the oldest objects of atomic collision theory: in the first Born
approximation it is the amplitude for a fast charged particle scattered by a hydrogenic atom to excite the atom with momentum
transfer $\mathbf q$~\cite{Bethe:1930}. It describes, more generally, the sudden change of an atom's
state whenever the orbiting particle or the nucleus receives a momentum kick: in collisions of
exotic atoms with matter, in nuclear $\beta$ decay, and in the weak decay of a bound particle into
another bound particle~\cite{Greub:1995,Faber:2009,Aslam:2020}. In the last case, the orbiting particle and therefore the reduced mass change, so the initial and final Bohr radii $a_1$ and $a_2$ differ. 

Closed forms of Eq.~\eqref{eq:def} have long been known~\cite{Omidvar:1969,Afanasyev:1995,Bersons:1997,Vrinceanu:1999},
and programs exist for the equal-mass case. The FORTRAN function DIFOFA of Santamarina R\'{\i}os and
Saborido Silva~\cite{SantamarinaRios:2003} and the three methods of Alizzi, Sen and
Silagadze~\cite{Alizzi:2021}, distributed with MuMuPy~\cite{Uskov:2022}, evaluate the form factor in
double precision. They share a numerical difficulty: the closed forms are alternating sums whose terms
are many orders of magnitude larger than the result, so precision is lost due to cancellation as the principal quantum numbers
grow. The authors of MuMuPy state that for $n>13$ their program, ``as a rule'', cannot give a reliable
result for this reason~\cite{Uskov:2022}.

The cancellation problem has been addressed before in two ways. Flannery and
Vrinceanu~\cite{Flannery:2002} computed $|F|^2$ for arbitrary $nlm\to n'l'm'$ transitions in exact
integer and rational arithmetic, with the momentum transfer approximated by a rational number, and
showed results up to $n=100$. Dewangan~\cite{Dewangan:2012} rewrote the terminating hypergeometric
functions as Jacobi polynomials and evaluated them by recurrence, reaching $n,n'\sim2000$ for
$ns\to n's$ transitions, for transitions between circular states ($l=|m|=n-1$) and for parabolic states (the states separable in parabolic coordinates, natural for an atom in an electric field); he noted that
an expression suited to practical calculation of an arbitrary $nlm\to n'l'm'$ Rydberg transition was
still lacking. Exact or arbitrary-precision evaluation is also established for related hydrogenic
quantities, such as dipole radial integrals~\cite{HoangBinh:2005} and bound--bound Gaunt
factors~\cite{Morabito:2014}.

Form factors between states with different Bohr radii arise whenever the nuclear charge or the
orbiting particle changes suddenly, since $a=\hbar/(\mu cZ\alpha)$ depends on both: the charge changes in
nuclear $\beta$ decay, and the orbiting particle changes in the weak decays of exotic
atoms~\cite{Greub:1995,Faber:2009,Aslam:2020}. These decay studies treat the initial particle in its
ground state, with the overlap in closed form~\cite{Greub:1995}, with one wave function replaced by its
value at the origin~\cite{Faber:2009}, or with numerical Dirac wave functions~\cite{Aslam:2020}; a
general expression for arbitrary
$nlm\to n'l'm'$ with unequal radii was derived in Ref.~\cite{Anjum:2023}.

The same applications need the plane wave multiplied by other operators whenever the interaction depends
on the bound particle's momentum or position. The momentum operator enters through the spatial part of a
weak current at first order in $p/m$ (Ref.~\cite{Faber:2009} and Section~\ref{sec:decay}), and through
velocity-dependent dark-matter--electron interactions, whose atomic responses contain the overlap of
$e^{i\mathbf q\cdot\mathbf r}$ times the electron momentum between bound and ionized
states~\cite{Catena:2020}. The operator $p^2$ appears at the next order of the same spinor expansion,
and powers $r^k$ give transition operators weighted by radial potentials, the Coulomb potential
($k=-1$) included. Without the plane wave, $r^k$
matrix elements between hydrogenic states are computed by HYDMATEL~\cite{Sanchez:1993}, and transition
amplitudes for general Lorentz structures with Dirac wave functions, in the long-wavelength limit, by
CINCO~\cite{Bauer:2024}. Among the published programs reviewed here, none provides the momentum, $r^k$
or $p^2$ form factors with the plane wave for arbitrary initial and final hydrogenic bound states.

This paper presents \hydroff, a program that combines these ideas into a general tool. It evaluates
Eq.~\eqref{eq:def} for arbitrary states and unequal radii; it keeps the amplitude with its
phase, including the irrational factors, in an exact algebraic form; it returns the form factor for a
general direction of $\mathbf q$ as a finite expansion in spherical harmonics; it provides the same overlaps with the momentum, $r^k$ or $p^2$ next to the plane wave; and it attaches to every printed
value a rigorous error bound, using ball arithmetic~\cite{Johansson:2017} for the only approximate step.

The work was motivated by a concrete process: the decay of a pion bound in an atom into a bound muon, $\pi^-\to\mu^-\bar\nu_\mu$ inside pionic helium, whose metastable states have been observed
by laser spectroscopy~\cite{Hori:2020}. Section~\ref{sec:decay} computes its rate in a hydrogen-like model, a calculation that relies on exact arithmetic, the momentum form factor and exact summation over final states.

The paper is organized as follows. Section~\ref{sec:formalism} derives the equations and discusses the evaluation
method, Section~\ref{sec:implementation} presents the implementation of these ideas in \hydroff, and Section~\ref{sec:validation} discusses the
validation and compares the package with the earlier programs. Section~\ref{sec:usage} shows how the package is
used, Section~\ref{sec:decay} applies the package to the decay of the bound pion into the bound muon, and Section~\ref{sec:conclusion} concludes.

\section{Formalism and evaluation method}
\label{sec:formalism}

\subsection{States, conventions and the partial-wave expansion}
\label{sec:partial-wave}

The states in a hydrogen-like atom are $\phi_{nlm}(\mathbf r;a)=R_{nl}(r;a)Y_{lm}(\hat{\mathbf r})$ with
\begin{equation}
R_{nl}(r;a)=\left(\frac{2}{na}\right)^{3/2}\sqrt{\frac{(n-l-1)!}{2n\,(n+l)!}}\;
\Big(\frac{2r}{na}\Big)^{l}e^{-r/(na)}\,L^{(2l+1)}_{n-l-1}\!\Big(\frac{2r}{na}\Big),
\end{equation}
where $L^{(\alpha)}_k$ are the generalized Laguerre polynomials in the convention of the
DLMF~\cite{DLMF}, $R_{nl}$ is positive near the origin, and the spherical harmonics carry the
Condon--Shortley phase. The initial and final states are quantized along the same axis. 
We normalize lengths on $a_1$, the Bohr radius of the initial state, 
so the final Bohr radius and the momentum of the plane wave are represented by the dimensionless quantities
\begin{equation}
    \rho=a_2/a_1,\quad q=|\mathbf{Q}|a_1/\hbar.
\end{equation}
With reduced masses $\mu_i$ and nuclear charges $Z_i$,
$a_i=\hbar/(\mu_i cZ_i\alpha)$ and $\rho=\mu_1Z_1/(\mu_2Z_2)$; since only $\rho$ enters, a change of the
orbiting particle and a change of the nuclear charge are treated alike.

With the Rayleigh expansion of the plane wave, the angular integral couples $l_1$ and $l_2$ to
$l\in L=\{|l_1-l_2|,|l_1-l_2|+2,\dots,l_1+l_2\}$, and
\begin{equation}
F(\mathbf q)=\sum_{l\in L,\,l\ge|m|}C_l\,Y_{lm}(\hat{\mathbf q}),\qquad m=m_1-m_2,\qquad C_l=N\,b_l\,I_l,
\label{eq:expansion}
\end{equation}
where
\begin{align}
N&=\frac{4\pi\,2^{2+l_1+l_2}}{\rho^{3/2+l_2}\,n_1^{2+l_1}\,n_2^{2+l_2}}
\sqrt{\frac{(n_1-l_1-1)!\,(n_2-l_2-1)!}{(n_1+l_1)!\,(n_2+l_2)!}},\\
b_l&=i^l(-1)^{m_1}\sqrt{\frac{(2l_1+1)(2l_2+1)(2l+1)}{4\pi}}
\begin{pmatrix}l_1&l_2&l\\0&0&0\end{pmatrix}
\begin{pmatrix}l_1&l_2&l\\m_1&-m_2&m_2-m_1\end{pmatrix},\\
I_l&=\int_0^\infty r^{2+l_1+l_2}\,e^{-\delta r}\,
L^{(2l_1+1)}_{n_1-l_1-1}\!\Big(\frac{2r}{n_1}\Big)\,L^{(2l_2+1)}_{n_2-l_2-1}\!\Big(\frac{2r}{\rho n_2}\Big)\,j_l(qr)\,\dd r,
\label{eq:radial}
\end{align}
with $\delta=1/n_1+1/(\rho n_2)$; the detailed derivation is given in \ref{app:partial}.
The expansion~\eqref{eq:expansion} is finite and exact: it is the form factor for every direction of
$\mathbf q$. For $\mathbf q$ along the quantization axis only $m_1=m_2$ survives, so the form factor reduces to
\begin{equation}
    F_{\rm aligned}=N\sum_l b_l\sqrt{(2l+1)/4\pi}\,I_l.
\end{equation}

\subsection{Exact radial integrals}
\label{sec:radial integral}

Expanding both Laguerre polynomials in powers of $r$ gives
\begin{equation}
    L^{(2l_1+1)}_{n_1-l_1-1}(2r/n_1)\,L^{(2l_2+1)}_{n_2-l_2-1}(2r/\rho n_2)=\sum_{j=0}^{k_1+k_2}c_j\,r^j,
\end{equation}
with $k_{1,2}=n_{1,2}-l_{1,2}-1$ and
\begin{equation}
\begin{aligned}
&c_j=\sum_{i=\max(0,\,j-k_2)}^{\min(j,\,k_1)}\lambda_i\Big(n_1,l_1,\frac2{n_1}\Big)\,
\lambda_{j-i}\Big(n_2,l_2,\frac2{\rho n_2}\Big),\\
&\lambda_i(n,l,\sigma)=\frac{(-\sigma)^i\,(n+l)!}{i!\,(n-l-1-i)!\,(2l+1+i)!}.
\end{aligned}
\label{eq:cj}
\end{equation}
The $c_j$ are rational for rational $\rho$, and they alternate in sign. This turns Eq.~\eqref{eq:radial} into
$I_l=\sum_j c_j J_{l,s_0+j}$, with $s_0=l_1+l_2-l$ and the moments
\begin{equation}
J_{l,s}(q,\delta)=\int_0^\infty r^{l+s+2}e^{-\delta r}j_l(qr)\,\dd r
=\frac{2^{l+1}(l+1)!\,q^l\,(2l+s+2)!}{(2l+2)!\,\delta^{2l+s+3}}\,H_{l,s}\!\Big(\frac{q^2}{\delta^2}\Big),
\label{eq:moments}
\end{equation}
where $H_{l,s}(u)={}_2F_1(l+\tfrac32+\tfrac s2,\,l+2+\tfrac s2;\,l+\tfrac32;\,-u)$ is a rational function
of $u$. Starting from 
\begin{equation}
    H_{l,-1}=(1+u)^{-l-1},\quad H_{l,0}=(1+u)^{-l-2},
\end{equation}
terms with higher $s$ are generated by the three-term recurrence
\begin{equation}
H_{l,s+1}=\frac{2(s+l+2)H_{l,s}-(s+1)H_{l,s-1}}{(s+2l+3)(1+u)},
\label{eq:recurrence}
\end{equation}
which follows from the Gegenbauer representation 
\begin{equation}
    H_{l,s}=t^{2l+s+3}C^{(l+1)}_{s+1}(t)/C^{(l+1)}_{s+1}(1),
\end{equation}
with $t=(1+u)^{-1/2}$. The prefactor in Eq.~\eqref{eq:moments} contains no $\sqrt\pi$ and no $\sqrt q$.
Hence, \emph{for rational $\rho$ and $q$, every $I_l$ is a rational number}, computed exactly from
rational coefficients and a rational recurrence. For $q=0$, Eq.~\eqref{eq:moments} reduces to $J_{0,s}(0,\delta)=(s+2)!/\delta^{s+3}$ and
$J_{l,s}(0,\delta)=0$ for $l>0$. \ref{app:moments} derives Eqs.~\eqref{eq:moments} and~\eqref{eq:recurrence}.

The coefficients $c_j$ alternate in sign, and the terms $c_jJ_{l,s_0+j}$ can exceed $I_l$ by many orders
of magnitude, so the sum cancels severely; for
$(n,0,0)\to(n,1,0)$ at $\rho=1.31$ and $q=0.1$ the cancellation reaches $\fpCancelHundred$ at $n=100$
(Section~\ref{sec:fixed}). In exact arithmetic, a proper treatment of the cancellation costs nothing but the length of the rationals.

\subsection{Exact form and rigorous rounding}

The 3j symbols are of the form $r\sqrt P$ with rational $r$ and $P$, and the square roots in $N$ are
ratios of factorials. All radicands are reduced to a rational times the square root of a square-free
integer by Legendre's formula for the prime factorization of factorials, without integer factoring.
Every aligned value, every harmonic coefficient $C_l$, and every operator coefficient therefore has the
exact form
\begin{equation}
i^k\,\pi^{a/2}\,\rho^{b/2}\sum_d c_d\sqrt d,\qquad c_d\in\mathbb Q,\ d\ \text{square-free},
\label{eq:exactform}
\end{equation}
with integers $k$, $a$ and $b$; the factor $\pi^{1/2}$ appears only in the general-direction coefficients.
Since the square roots of distinct square-free integers are linearly independent over $\mathbb Q$, a value
is zero exactly when all its $c_d$ vanish. \hydroff\ reports such values as exact zeros, distinct from
small nonzero values.

The results in \hydroff\ are kept in the exact form \eqref{eq:exactform} until the last step,  the only approximate one, where $d^{1/2}$, $\pi^{1/2}$ and $\rho^{1/2}$ are evaluated in Arb
ball arithmetic~\cite{Johansson:2017}, and the precision is raised until the ball's radius is below the
requested tolerance, by default $10^{-10}|F|$ (an absolute floor can be added). The printed decimal is
the ball's midpoint rounded to the requested number of digits plus two, and the reported error bound is
the radius plus that rounding error, computed exactly. It is a rigorous bound on the difference between
the printed number and the value of the formulas as implemented. That these formulas equal
Eq.~\eqref{eq:def} rests on the validation of Section~\ref{sec:validation}.

Products of values like \eqref{eq:exactform} are internally kept in the same form, and so are sums of terms with a common prefactor. \hydroff\
uses this to return $|F|^2$, the direction average
$(4\pi)^{-1}\!\int|F|^2\dd\Omega_q=(4\pi)^{-1}\sum_l|C_l|^2$ and similar bilinear averages exactly, so
they can be summed over final states before a single rigorous rounding. Values at a specified angle are
evaluated from the exact coefficients with Arb's spherical harmonics; they carry a rigorous bound too,
and report whether the requested accuracy was attained. At a direction where the value is exactly zero, for example a Cartesian component at a symmetric angle, the method cannot reach the requested relative accuracy, because ball arithmetic can bound such a value but in general cannot prove it zero, and a relative tolerance of $10^{-10}|F|=0$ is never met. \hydroff\ then raises the precision up to a cap, returns the value with its rigorous, very small absolute bound, and reports that the target was not met; an absolute floor, the spherical components or the aligned form factor avoid this.

\subsection{Operator form factors}
\label{sec:operators}

Rates beyond the simplest approximation need matrix elements of operators between the same states.
\hydroff\ provides, with $\mathbf p=-i\nabla$ in units of $\hbar/a_1$,
\begin{equation}
\mathbf G=\langle f|e^{i\mathbf q\cdot\mathbf r}\,\mathbf p\,|i\rangle,\qquad
W_k=\langle f|e^{i\mathbf q\cdot\mathbf r}\,r^k|i\rangle\ (k\ge-1),\qquad
T=\langle f|e^{i\mathbf q\cdot\mathbf r}\,p^2|i\rangle,
\end{equation}
and the corresponding quantities with $\mathbf p$ acting on the final state. The gradient of
$R(r)Y_{lm}$ has components with orbital angular momentum $l\pm1$ and radial functions
$R'-lR/r$ and $R'+(l+1)R/r$, which are again polynomials times an exponential; the radial integrals then
need the moments~\eqref{eq:moments} with $s\ge-1$, including
$J_{l,-1}=2^l\,l!\,q^l/(\delta^2+q^2)^{l+1}$. The spherical components of $\mathbf G$ are finite expansions
in $Y_{\lambda,m+\mu}(\hat{\mathbf q})$, and the longitudinal projection $\hat{\mathbf q}\cdot\mathbf G$ is an
expansion in $Y_{\lambda m}$. The $p^2$ form factor is reduced exactly with the Schr\"odinger equation,
$T=-F/n_1^2+2W_{-1}$. Since $\mathbf p\,e^{i\mathbf q\cdot\mathbf r}=e^{i\mathbf q\cdot\mathbf r}(\mathbf p+\mathbf q)$,
the two orderings obey $\mathbf G_{\rm final}=\mathbf G+\mathbf qF$ and
$T_{\rm final}=T+2\mathbf q\cdot\mathbf G+q^2F$; for $q>0$ this gives
\begin{equation}
\hat{\mathbf q}\cdot\mathbf G=\frac{F\,\big(n_1^{-2}-(\rho n_2)^{-2}-q^2\big)+2(\rho^{-1}-1)\,W_{-1}}{2q}.
\label{eq:longitudinal}
\end{equation}
\ref{app:operators} derives these relations and provides the equations to evaluate these operator form factors. Their harmonic coefficients, and their values for $\mathbf q$ along the quantization axis, again have the exact form~\eqref{eq:exactform}. Operators that would introduce
$\arctan(q/\delta)$, such as $r^{-2}$ or the traceless part of $\partial_i\partial_j$, are not provided.

\section{Implementation}
\label{sec:implementation}

\hydroff\ is a pure-Python package; its only run-time dependency is python-flint~\cite{PythonFlint},
which provides FLINT's exact integers and rationals and Arb's balls~\cite{FLINT,Johansson:2017}. The
modules are:
\begin{itemize}
\item \texttt{radial}: the Laguerre coefficients, the recurrence~\eqref{eq:recurrence}, the moments and the
  exact radial integrals;
\item \texttt{wigner}: exact 3j symbols with their radicands reduced by Legendre's formula;
\item \texttt{exact}: the exact algebraic values~\eqref{eq:exactform} and their rigorous decimal output;
\item \texttt{formfactor} and \texttt{operators}: the targets, assembled from the pieces above;
\item \texttt{config} and \texttt{cli}: configuration files, sweeps over final states, parallel workers and
  JSON output.
\end{itemize}

\paragraph{Work avoided and reused} Only the pieces a requested target needs are computed; for example,
the aligned form factor with $m_1\neq m_2$ is returned as an exact zero without radial work. The radial
integrals do not depend on $m_1$ or $m_2$ and are cached, so a sweep over magnetic quantum numbers does
the radial work only once. Laguerre coefficients, recurrence sequences and 3j symbols are cached as well.

\paragraph{Inputs} $\rho$ and $q$ may be given as decimal strings, fractions or integers, all of which are
exact. A floating-point number is taken at its exact binary value to keep the result and its bound tied to the number actually given. Floating-point numbers are usually longer and therefore slower
(Section~\ref{sec:scaling}); this is documented, and strings are recommended.

\paragraph{Parallelism and resources} Independent transitions are distributed over worker processes,
whose number, and the number of FLINT threads per worker, are configuration options. FLINT's internal
threading does not speed up these rational sums (Section~\ref{sec:scaling}), so parallelism over
transitions is the useful kind.

\paragraph{Tests and platforms} The test suite (123 tests) checks closed forms, exact identities,
symmetries, independent numerical references and the configuration interface. It passes on Linux,
Windows and macOS (Apple silicon and Intel) with Python 3.11--3.13 and python-flint 0.6--0.9.
 
\paragraph{How the program was developed}
Some of us earlier implemented the partial-wave expansion of Section~\ref{sec:partial-wave}
and the radial sums of Section~\ref{sec:radial integral} by hand, in a double-precision program
written in 2021--22. \hydroff\ is a new program. Its code, tests and documentation were written by an
AI coding agent (Claude Code), working to a specification and under the direction of the authors; the
agent chose the exact-arithmetic route among the options the specification allowed. A second agent
(Codex) audited the equations independently, reviewed the code, and computed the independent numerical
references of Section~\ref{sec:validation} by methods that share no code with \hydroff: the first
before it had seen the program's code, the later ones without consulting it.

\section{Validation and performance}
\label{sec:validation}

\subsection{Correctness}

The rigorous bounds concern the arithmetic. That the formulas implement Eq.~\eqref{eq:def} is supported by
checks of four kinds.
\begin{itemize}
\item \emph{Closed forms and identities.} Closed forms such as $1s\to1s$ for unequal radii, exact
  orthonormality at $q=0$, the state-swap symmetry, and, for the operator form factors, the two
  identities of Section~\ref{sec:operators}, which hold with zero exact difference for all 3,025 ordered
  pairs of states with $n\le5$ at five $(\rho,q)$ points.
\item \emph{Independent numerical references.} Codex computed the form factor by numerical integration of
  Eq.~\eqref{eq:def} at high working precision, by methods that share no code with \hydroff\ (Section~\ref{sec:implementation}): ten general-direction
  cases at low $n$, 132 values of the operator form factors, and \highnCases\ transitions with both
  principal quantum numbers between 25 and 50, by a rotated radial contour at 100--180 digits. The last
  set includes $(40,0,0)\to(40,1,0)$ at $\rho=1.31$, $q=0.1$, where the series cancels by about $\fpCancelForty$.
  These results all agree with \hydroff\ to the precision stored; the largest relative difference is \highnWorst.
\item \emph{Published exact values at large $n$.} Dewangan's Table~15~\cite{Dewangan:2012} gives
  $n'^{3/2}F(1s\to n's)$ from his exact Jacobi-polynomial route for $n'$ up to \dewanganMaxN. \hydroff\
  agrees with \dewanganAgree\ of the \dewanganTotal\ entries to all printed digits. The remaining entry, for
  $q=\dewanganBadQ$ and $n'=\dewanganBadN$, is printed as \dewanganBadPrinted; \hydroff\ gives \dewanganBadOurs, which
  fits the trend of the column, so the printed value seems to be a transposition of digits.
\item \emph{Coverage of the input domain.} Every target was met over a matrix of 24 transitions with $n\le20$ at six values of $\rho$ from 0.1 to 10 and six of $q$ from 0 to 100; five transitions with $n$ between 25 and 50 at $\rho$ from 0.01 to 100 and $q$ from $10^{-6}$ to 1000; all aligned pairs with $n\le10$; and requests of up to 50 digits.
\end{itemize}

\subsection{Comparison with double-precision programs}

We compared \hydroff\ with DIFOFA~\cite{SantamarinaRios:2003} and with the three methods of
MuMuPy's \texttt{FTRANS}~\cite{Uskov:2022}, on the same machine (an Intel Core i7-13700K under Linux, WSL~2)
and for the same transitions. Both programs treat equal masses only. Their FORTRAN sources were compiled with
gfortran~13.3 at \texttt{-O2} and called through small drivers, which are distributed with \hydroff. Both programs return real quantities with their own phase conventions, so we compare magnitudes with $|F|$ in
the corresponding geometry: DIFOFA quantizes along an axis perpendicular to $\mathbf q$, which
corresponds to $|F(\theta_q=\pi/2)|$, and MuMuPy, with its option for an axis along $\mathbf q$, to
$|F_{\rm aligned}|$. At low $n$ their relative differences from \hydroff\ are below $10^{-12}$ for MuMuPy and $10^{-8}$ for DIFOFA. The comparison used
\hydroff~\envHydroff\ with python-flint~\envFlint\ and Python~\envPython.

\paragraph{Accuracy} As a common workload we use the diagonal transitions $(n,l,m)\to(n,l,m)$ with $n\le30$, $0\le l<n$, $0\le m\le l$, at $\rho=1$ and $q=0.66$ (\accTransitions\ transitions): equal radii are the only case both programs treat, and the set covers every $l$ and $m$ up to the $n$ where they begin to fail. Table~\ref{tab:accuracy} gives the worst relative error of each code,
against \hydroff's values computed to 20 digits with rigorous bounds. DIFOFA loses accuracy steadily
from $n\approx15$ and fails from $n=27$; MuMuPy's methods 1 and 3 keep errors below $10^{-9}$ through $n=26$ and
overflow from $n=27$; method 2 degrades earlier. At this point the cancellation is mild, about $\fpMildRange$ for low $l$.
At $q=0.1$, where it is severe, the errors of MuMuPy's methods 1 and 3 reach \worstMuMuPyOneSmallQ\ and
\worstMuMuPyThreeSmallQ\ for transitions with $n$ between 10 and 50; method 2 does best, with errors up
to \worstMuMuPyTwoSmallQ, but fails for circular states with $n\ge30$.

\begin{table}[t]
\centering
\caption{Worst relative error of the double-precision programs against \hydroff\ on the diagonal workload
($n\le30$, $\rho=1$, $q=0.66$), by principal quantum number $n$. ``fail'' counts NaN or overflow.}
\label{tab:accuracy}
\footnotesize\setlength{\tabcolsep}{4pt}
\begin{tabular}{rllll}
\toprule
$n$ & DIFOFA & MuMuPy, method 1 & method 2 & method 3 \\
\midrule
10 & $4\times10^{-11}$ & $6\times10^{-12}$ & $7\times10^{-9}$ & $8\times10^{-12}$ \\
15 & $5\times10^{-8}$ & $3\times10^{-11}$ & $8\times10^{-6}$ & $3\times10^{-11}$ \\
20 & $6\times10^{-4}$ & $5\times10^{-11}$ & $3\times10^{-1}$ & $5\times10^{-11}$ \\
25 & $3$ & $4\times10^{-10}$ & $7\times10^{2}$ & $4\times10^{-10}$ \\
27 & $3\times10^{1}$ (27 fail) & $10^{168}$ & $10^{168}$ & $10^{168}$ \\
30 & $4\times10^{1}$ (114 fail) & $10^{185}$ (30 fail) & $10^{185}$ (30 fail) & $10^{185}$ (30 fail) \\
\bottomrule
\end{tabular}

\end{table}

\paragraph{Speed} Table~\ref{tab:timing} gives the time for the whole diagonal workload up to $n=N$,
every code single-threaded. For \hydroff\ the first (cold) pass after clearing its caches and the later
(warm) passes are shown; the warm passes reuse the radial integrals across $m$. We compare in matching geometries. At $N=10$, DIFOFA is about \timeRatioMatchedFirst\ times faster than
\hydroff\ at $\theta_q=\pi/2$, and MuMuPy about \timeRatioMumuFirst\ times faster than \hydroff\ in the
aligned geometry. The gap closes as $n$ grows: at $N=\timeNmaxPrev$ and $N=\timeNmaxLast$ \hydroff\ needs
\timeRatioMatchedPrev\ and \timeRatioMatchedLast\ times DIFOFA's time, and in the aligned geometry it is
faster than all three MuMuPy methods at $N=\timeNmaxLast$. These workloads already contain the
inaccurate and failed results of Table~\ref{tab:accuracy}. The fair summary is that \hydroff\ costs a
small factor in time where the double-precision programs begin to fail, and gives a guaranteed answer.

\begin{table}[t]
\centering
\caption{Seconds for the diagonal workload with $n\le N$ ($\rho=1$, $q=0.66$), single-threaded.
\hydroff: cold / warm pass, for $\mathbf q$ along the quantization axis and at $\theta_q=\pi/2$ (DIFOFA's
geometry). FORTRAN codes: the median of the passes after the first. Measured on an otherwise idle
machine, with \hydroff~\envHydroff.}
\label{tab:timing}
\footnotesize\setlength{\tabcolsep}{4pt}
\begin{tabular}{rrllll}
\toprule
 & & \multicolumn{2}{c}{\hydroff, cold / warm} & & \\
\cmidrule(lr){3-4}
$N$ & transitions & aligned & $\theta_q=\pi/2$ & DIFOFA & MuMuPy 1 / 2 / 3 \\
\midrule
10 & 220 & 0.060 / 0.045 & 0.10 / 0.087 & 0.0018 & 0.0036 / 0.0045 / 0.0050 \\
20 & 1{,}540 & 0.74 / 0.62 & 1.3 / 1.2 & 0.10 & 0.26 / 0.36 / 0.41 \\
30 & 4{,}960 & 4.4 / 3.3 & 6.7 / 5.9 & 1.3 & 3.7 / 5.2 / 5.8 \\
40 & 11{,}480 & 14 / 11 & 22 / 20 & 8.1 & 25 / 35 / 40 \\
\bottomrule
\end{tabular}

\end{table}

\subsection{Why not a fixed higher precision?}
\label{sec:fixed}

One could sum the same series in a fixed higher precision. Table~\ref{tab:fixed} shows a favourable
version of this: every exact term is converted to $P$ digits and the terms are summed at $P$ digits, so
only the summation is approximate. With $C=\sum_j|t_j|/|\sum_jt_j|$ the cancellation of the terms $t_j$,
the errors stay somewhat below $10^{-P}C$. Ten correct digits therefore need about $\log_{10}C+10$
digits of working precision, which is \fpTableDigitsMin--\fpTableDigitsMax\ for the transitions of the
table and \fpDigitsMin--\fpDigitsMax\ over all \fpCases\ cases of the study. Since $C$ contains the sum being computed, it is not known in advance.
A fixed precision either wastes work or fails without warning; the exact route needs no such choice and
states its error.

\begin{table}[t]
\centering
\caption{Relative error of the series summed at a fixed precision of $P$ digits, for
$(n,0,0)\to(n,1,0)$ at $\rho=1.31$ and $q=0.1$. $C$ is the cancellation $\sum_j|t_j|/|\sum_jt_j|$ of the
radial sum, computed from the exact terms; ``digits needed'' is $\lceil\log_{10}C\rceil+10$, the smallest
$P$ with $10^{-P}C\le10^{-10}$. Both are known only after the sum has been evaluated accurately.}
\label{tab:fixed}
\footnotesize\setlength{\tabcolsep}{4pt}
\begin{tabular}{rrrlll}
\toprule
$n$ & $C$ & digits needed & 16 digits & 32 digits & 50 digits \\
\midrule
20 & $10^{14.4}$ & 25 & $8\times10^{-5}$ & $2\times10^{-20}$ & $10^{-37}$ \\
50 & $10^{22.2}$ & 33 & $2\times10^{4}$ & $2\times10^{-12}$ & $5\times10^{-30}$ \\
75 & $10^{24.6}$ & 35 & $10^{7}$ & $2\times10^{-10}$ & $2\times10^{-27}$ \\
100 & $10^{26.9}$ & 37 & $2\times10^{9}$ & $2\times10^{-7}$ & $4\times10^{-25}$ \\
\bottomrule
\end{tabular}

\end{table}

\subsection{Cost at large $n$}
\label{sec:scaling}

Table~\ref{tab:scaling} gives the cost of single transitions $(n,l,0)\to(n,l\pm1,0)$ for five values of
$l$ per $n$, at $\rho=1.31$ and $q=0.1$ and 15, each in a fresh process so that its time and memory are its
own. All \scalingCases\ cases met their rigorous ten-digit target, with values as small as
$10^{\scalingSmallestExp}$. The slowest case grows roughly as $n^{\scalingExponent}$ from $n=100$ to $300$,
and the bit length of the largest exact coefficient (numerator plus denominator) grows about
linearly with $n$. The cost also grows with the length of the
inputs: giving $\rho$ and $q$ with 50 significant digits instead of 3 makes a transition with $n=50$
about \digitsSlowdown\ times slower, and a Python float costs about as much as 15 decimal digits. With 1, 2 or 4
FLINT threads the time did not change beyond measurement scatter for the two transitions tested. At the $n$ of Dewangan's exact calculations~\cite{Dewangan:2012}, \hydroff\ takes on one core about \dewNsMinutes~min for $ns\to(n+1)s$ at $n=2000$, and \dewCircMinutes~min for adjacent circular states at $n=1500$ (over an hour at $n=2000$). For these classes his Jacobi-polynomial recurrences are far faster; \hydroff\ adds a proven error and uses the same code for every transition, and takes about \dewGeneralMinutes~min for a general transition $(1000,500,m)\to(1001,501,m')$, a case he described as lacking a practical method.

\begin{table}[t]
\centering
\caption{Cost of single transitions $(n,l,0)\to(n,l\pm1,0)$ at $\rho=1.31$, $q=0.1$ and 15, each in a fresh
process: wall time of the fastest and slowest of the ten cases per $n$, the peak memory of the slowest, and
the bit length (numerator plus denominator) of the largest rational coefficient $c_d$ of the result.}
\label{tab:scaling}
\footnotesize\setlength{\tabcolsep}{4pt}
\begin{tabular}{rrrrr}
\toprule
$n$ & fastest case (s) & slowest case (s) & its peak memory (MiB) & largest coefficient (bits) \\
\midrule
25 & 0.0017 & 0.0081 & 27 & 2{,}822 \\
50 & 0.0059 & 0.0524 & 28 & 6{,}273 \\
75 & 0.017 & 0.174 & 33 & 9{,}489 \\
100 & 0.036 & 0.439 & 40 & 13{,}413 \\
150 & 0.12 & 1.62 & 64 & 20{,}827 \\
200 & 0.28 & 4.08 & 112 & 28{,}421 \\
250 & 0.57 & 9.25 & 154 & 36{,}204 \\
300 & 0.97 & 16.6 & 257 & 44{,}074 \\
\bottomrule
\end{tabular}

\end{table}

\section{Usage and examples}
\label{sec:usage}

\hydroff\ installs with \texttt{pip}, which also installs python-flint. It is used from Python or from a
configuration file; the manual distributed with the program describes every option.

\subsection{Configuration files}
\label{sec:usage-config}

A configuration file in TOML lists the parameters, the accuracy, the targets and the transitions, single
or as sweeps over final states:
\begin{lstlisting}[language={}]
[parameters]
rho = "1.31"              # a2/a1
q = ["0.66", "2"]         # |Q| a1/hbar; a list runs each

[accuracy]
digits = 10               # |error| <= 10^-10 |value|

[run]
targets = ["form_factor_aligned", "form_factor_general"]
workers = 1               # worker processes

[[transition]]
initial = [3, 2, 1]
final = [2, 1, 1]

[[sweep]]                 # final states n2 = 1..3, m2 = m1
initial = [2, 1, 0]
n2 = [1, 3]
m2 = "aligned"
\end{lstlisting}
The command \texttt{hydroff run.toml -o run.json} writes every result with its error bound in JSON.
An excerpt of the output:
\begin{lstlisting}[language={},basicstyle=\ttfamily\scriptsize]
{"hydroff_version": "1.0.0",
 "results": [
  {"initial": {"n": 3, "l": 2, "m": 1}, "final": {"n": 2, "l": 1, "m": 1},
   "rho": "131/100", "q": "33/50", "l_values": [1, 3],
   "form_factor_aligned": {
     "real": "0", "imag": "1.77142772723e-1",
     "error_bound": "2.0e-14", "error_bound_kind": "rigorous",
     "target_met": true, "exact_zero": false,
     "working_precision_bits": 73},
   "form_factor_general": [...]},
  ... (14 results in all)]}
\end{lstlisting}
Here $\rho$ and $q$ are echoed as exact fractions; the printed value carries two guard digits, and
\texttt{error\_bound} bounds its distance from the exact value.

\subsection{Python interface}
\label{sec:usage-api}

From Python, the first calculation of the configuration file, followed by further features:
\begin{lstlisting}[language=Python]
import hydroff

# The first calculation of the configuration file; strings keep decimals exact.
res = hydroff.compute((3, 2, 1), (2, 1, 1), rho="1.31", q="0.66",
                      targets=["form_factor_aligned", "form_factor_general"])
print(res.form_factor_aligned)

# General direction: F(theta, phi) = sum_l C_l Y_lm(theta, phi).
F = res.form_factor_general
for t in F.terms:
    print(t.l, t.m, t.coefficient)
print(F.evaluate(theta="0.7", phi="0.25"))
print(F.direction_average_abs_squared())

# Large n, 30 significant digits, despite severe cancellation.
big = hydroff.compute((100, 0, 0), (100, 1, 0), rho="1.31", q="0.1",
                      digits=30)
print(big.form_factor_aligned)

# Operator form factors: momentum and p^2 on the initial state.
args = ((16, 15, 0), (1, 0, 0), "1.30937", "16.722")
print(hydroff.gradient_form_factor(*args).aligned()["z"])
print(hydroff.kinetic_form_factor(*args).evaluate("0", "0"))
\end{lstlisting}
prints
\begin{lstlisting}[language={},basicstyle=\ttfamily\scriptsize]
1.77142772723e-1j (|error| <= 2.0e-14)
1 0 9.56812254420e-2j (|error| <= 3.9e-14)
3 0 1.74706531796e-1j (|error| <= 3.9e-13)
3.20124743187e-2j (|error| <= 1.2e-14)
3.15741675713e-3 (|error| <= 4.7e-15)
-6.5495406340922464891871001885637e-7j (|error| <= 1.8e-40)
9.65206438503e-37j (|error| <= 1.2e-49)
-2.39940291913e-36j (|error| <= 4.4e-48)
\end{lstlisting}
Each line gives the value and its rigorous bound; the first repeats the value of the excerpt above. The general expansion has two terms, $l=1$ and $l=3$,
with $m=m_1-m_2=0$; its value at an angle and its exact direction average follow. The transition with
$n=100$ is printed to 30 digits.

\section{Bound pion decaying to a bound muon}
\label{sec:decay}

We now turn to the process that motivated the program. Its rate needs overlaps between states of
different Bohr radii at a large momentum transfer, summed exactly over many final states, together with
the momentum form factor of Section~\ref{sec:operators}: everything \hydroff\ provides.

\subsection{The process}

A negative pion bound in an atom can decay through $\pi^-\to\mu^-\bar\nu_\mu$ like a free one. The
neutrino carries away about 30~MeV of momentum, and the recoil of the muon relative to the nucleus is
far larger than the Bohr momenta of either particle, so the muon usually leaves the atom. With a small
probability it stays bound. For $(\pi^+e^-)\to(\mu^+e^-)\nu$, where the electron is the spectator, Greub
\emph{et al.}~\cite{Greub:1995} found a branching ratio of order $10^{-11}$; Faber
\emph{et al.}~\cite{Faber:2009} estimated the bound-state decay of ground-state pionic hydrogen. Our
interest comes from pionic helium, whose metastable states with $(n,l)\approx(17,16)$ live long enough for
laser spectroscopy~\cite{Hori:2020,Hori:2014}. We treat the hydrogen-like ion, a pion or muon around a
bare nucleus with no electron, as a model system, for $Z=2$ (helium) and $Z=1$ (hydrogen).

\subsection{Kinematics and the rate}

The initial atom is at rest, and binding energies are neglected, so one set of kinematics serves every
channel. The masses are $m_\pi$ from the PDG~\cite{PDG:2024}, and $m_\mu$, the nuclear masses and
$\alpha$ from CODATA 2022~\cite{CODATA:2022}. For a nucleus of mass $M$, with $M_i=M+m_\pi$ and $M_f=M+m_\mu$, the neutrino energy is
$E_\nu=(M_i^2-M_f^2)/(2M_i)$; the final atom recoils, and the fraction $M/(M+m_\mu)$ of the muon's momentum
change enters the relative coordinate, so the form factor is needed at $Q=E_\nu M/(M+m_\mu)$. For helium
(hydrogen) this gives $E_\nu=\EnuHe$ (\EnuH)~MeV, $Q=\QHe$ (\QH)~MeV, $\rho=\mu_\pi/\mu_\mu=\rhoHe$ (\rhoH) and
$q=Qa_1=\qHe$ (\qH). The overlaps fall steeply with $q$, so these values must include the recoil and
the reduced masses.

The weak interaction is $g\,(D_\alpha\phi_\pi)\,\bar\mu\gamma^\alpha(1-\gamma_5)\nu$. We integrate by parts and use the bound muon's Dirac equation, with the Coulomb field
inside the covariant derivative, which reduces the operator to $g\,m_\mu\phi_\pi\bar\mu(1-\gamma_5)\nu$.
Expanding the muon's spinor to first order in $p/m_\mu$ and normalizing on the free width
$\Gfree=|g|^2m_\mu^2p_{\rm free}^2/(\pi m_\pi)$ gives, for each channel $(n_1l_1)\to(n_2l_2)$,
\begin{equation}
\frac{\Gamma}{\Gfree}=R\left[\Big(1+\frac{E_\nu}{m_\mu}\Big)A+\frac{s}{m_\mu}\,C\right],\qquad
A=\sum_{m_2}\langle|F|^2\rangle,\quad C=\sum_{m_2}{\rm Re}\,\langle F^*\,\hat{\mathbf q}\cdot\mathbf G\rangle,
\label{eq:rate}
\end{equation}
averaged over $m_1$, which both sums are independent of. Here $\langle\cdot\rangle$ averages over the
neutrino direction, $s=\hbar/a_1$, $\mathbf G$ is the momentum form factor of
Section~\ref{sec:operators}, and $R=J(E_\nu/p_{\rm free})^2$ combines the bound-state phase space with the
recoil Jacobian $J=(M_i-E_\nu)/M_i$; $R=\RHe$ (\RH). The term $RA$ alone is the leading, ``scalar'' rate.
The derivation is given in \ref{app:decay}.

The sums in Eq.~\eqref{eq:rate} are evaluated exactly. $A$ and
$B=\sum_{m_2}{\rm Re}\langle F^*W_{-1}\rangle$ are rational, and $C$ follows from them through
Eq.~\eqref{eq:longitudinal}; summing the full gradient form factor over $m_2$ instead gives the same
rational number. With decimal masses $R$ is rational too, so each rate is an exact rational and its
printed digits are correctly rounded. As a check, for $(17,16)\to1s$ the program gives $\Gamma/(\Gfree A)=\benchmarkSeventeen$; an independent analytic calculation of this channel gives the same $A$ and $\Gamma$ to all \benchmarkSeventeenDigits\ significant digits compared.

\subsection{Results}

\begin{figure}[t]
\centering
\begin{tikzpicture}
\begin{axis}[
  name=left, width=0.40\textwidth, height=0.38\textwidth,
  xlabel={$n_2$}, ylabel={share of the bound-muon rate},
  ymode=log, ymin=1e-4, ymax=1.5, xmin=0.5, xmax=20.5, xtick={1,5,10,15,20},
  legend style={font=\scriptsize, at={(0.97,0.97)}, anchor=north east, draw=none, fill=none},
  title={(a) summed over $l_2$}, title style={font=\small},
  tick label style={font=\scriptsize}, label style={font=\small}]
\addplot[only marks, mark=*, mark size=1.6pt, blue!70!black]
  table[x=n2, y=he1716] {generated/decay_by_n2.dat};
\addlegendentry{$Z=2$, $(17,16)$}
\addplot[only marks, mark=o, mark size=2.4pt, red!70!black]
  table[x=n2, y=he170] {generated/decay_by_n2.dat};
\addlegendentry{$Z=2$, $(17,0)$}
\addplot[only marks, mark=x, mark size=2.4pt, green!45!black]
  table[x=n2, y=h1716] {generated/decay_by_n2.dat};
\addlegendentry{$Z=1$, $(17,16)$}
\addplot[domain=1:20, samples=40, gray, dashed] {1/(1.2008*x^3)};
\addlegendentry{$n_2^{-3}/\sum_{n\le20} n^{-3}$}
\end{axis}
\begin{axis}[
  at={(left.east)}, anchor=west, xshift=1.1cm,
  width=0.40\textwidth, height=0.38\textwidth,
  xlabel={$n_2$}, ylabel={$l_2$}, xmin=0.5, xmax=20.5, ymin=-0.5, ymax=19.5,
  xtick={1,5,10,15,20}, ytick={0,5,10,15},
  colormap/viridis, colorbar, colorbar style={ylabel={$\log_{10}(\Gamma/\Gamma_{\rm free})$}, font=\scriptsize},
  point meta min=-160, point meta max=-80,
  title={(b) $Z=2$, $(17,16)$, each channel}, title style={font=\small},
  tick label style={font=\scriptsize}, label style={font=\small}]
\addplot[scatter, only marks, mark=square*, mark size=2.2pt, point meta=explicit]
  table[x=n2, y=l2, meta=log10rate] {generated/decay_helium_17_16.dat};
\end{axis}
\end{tikzpicture}
\caption{Distribution of the bound-muon rate over final states. (a) Share of each $n_2$, summed over
$l_2$, for three initial states; the dashed line is $n_2^{-3}$, normalized over $n_2\le20$. (b) Each
channel $(n_2,l_2)$ for the $(17,16)$ pion in helium.}
\label{fig:decay}
\end{figure}
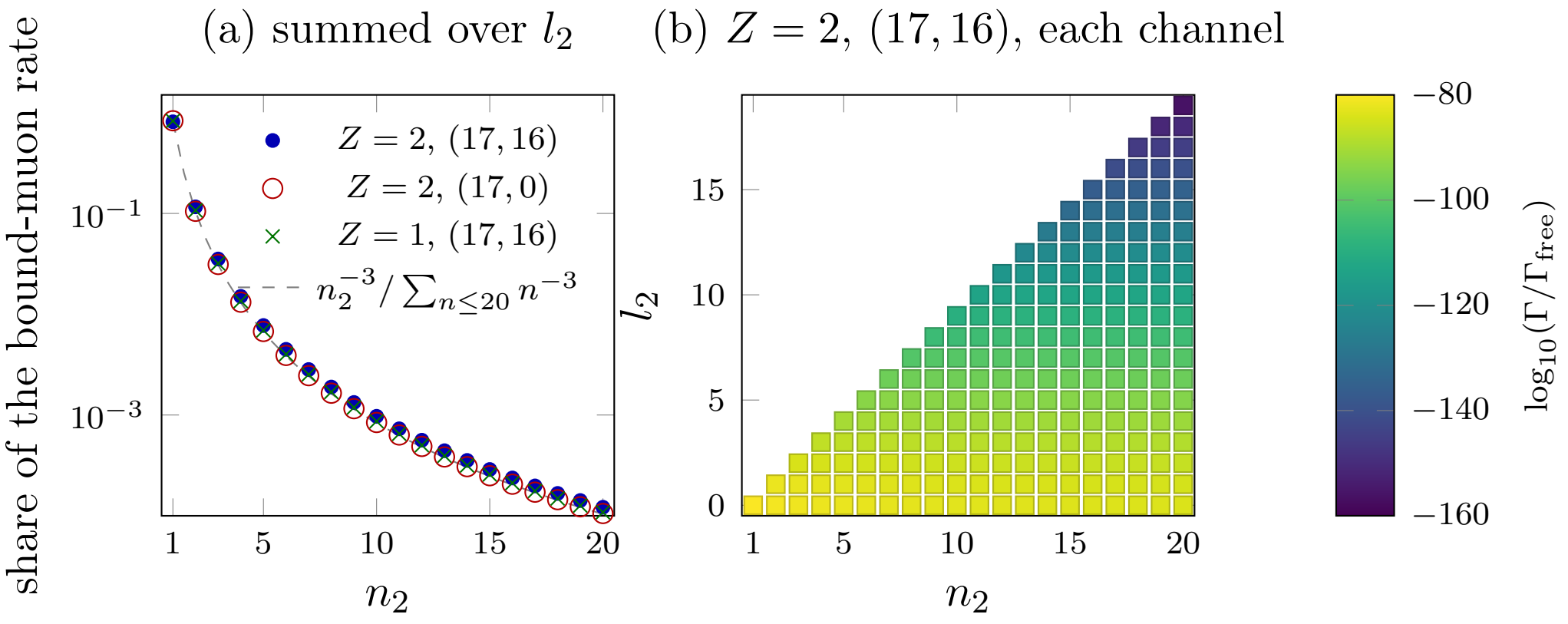

Table~\ref{tab:decay} gives the rate from $(17,16)$, and from the low-$l$ state $(17,0)$ for contrast,
summed over all bound muon states with $n_2\le20$; raising the cutoff to 25 changes the totals by less
than one part in $10^{3}$. Figure~\ref{fig:decay} shows how the rate is distributed over final states.

\begin{table}[t]
\centering
\caption{$\Gamma/\Gfree$ in the hydrogen-like model, summed over bound muon states with $n_2\le20$:
the scalar term $RA$, the first-order result of Eq.~\eqref{eq:rate}, their ratio, and the shares of the
muon $1s$ state and of all $s$ states.}
\label{tab:decay}
\footnotesize\setlength{\tabcolsep}{4pt}
\begin{tabular}{clllrrr}
\toprule
$Z$ & $(n_1,l_1)$ & scalar & scalar + vector & ratio & 1s (\%) & all s (\%) \\
\midrule
2 & $(17,16)$ & $4.42\times10^{-81}$ & $5.13\times10^{-81}$ & 1.161 & 81.1 & 98.1 \\
2 & $(17,0)$ & $4.38\times10^{-12}$ & $5.00\times10^{-12}$ & 1.143 & 83.1 & 99.9 \\
1 & $(17,16)$ & $2.81\times10^{-93}$ & $3.30\times10^{-93}$ & 1.172 & 82.7 & 99.5 \\
1 & $(17,0)$ & $1.67\times10^{-14}$ & $1.93\times10^{-14}$ & 1.156 & 83.2 & 100.0 \\
\bottomrule
\end{tabular}

\end{table}

Three features stand out.
\begin{enumerate}
\item \emph{The muon ends in an $s$ state, mostly $1s$.} The $1s$ carries \shareSixteenHe\% of the rate from
  $(17,16)$ in helium and 81--83\% in every case of Table~\ref{tab:decay}, and the shares fall as
  $n_2^{-3}$ (Fig.~\ref{fig:decay}a), the law of $|\phi_{n_2s}(0)|^2$. At $q\gg1$ the overlap is set by the
  non-analytic behaviour of the wave functions at the nucleus, above all the cusp of the $s$ states: the
  Fourier transform of a sufficiently smooth, rapidly decaying product would fall faster than any power
  of $q$. The final
  distribution is therefore almost independent of the initial state.
\item \emph{The orbital angular momentum of the pion suppresses the rate enormously.} As given in the table, the decay of the circular pion into a bound muon is about \rateSixteenHe\ of the free width in the helium model. The suppression largely comes from the angular momentum of the circular state. The circular pion's wave function vanishes as $(2r/n)^{16}$ at the nucleus, the region the large momentum transfer probes. Each power of $r$  then costs a factor $2/(nq)\approx1/140$ in the amplitude, giving a factor of about $10^{-69}$ in $|F|^2$ relative to the $(17,0)$ pion.
\item \emph{The first-order term matters at the 15\% level.} It raises the rate by a factor of
  1.14--1.17 (Table~\ref{tab:decay}). For a circular pion and a muon $s$ state, the dominant part comes
  from the muon's cusp.
\end{enumerate}

\subsection{Comparison with earlier calculations}

\paragraph{Greub and co-workers}
For $(\pi^+e^-)\to(\mu^+e^-)\nu$ with $1s$ states, Greub
\emph{et al.}~\cite{Greub:1995} normalize a static approximation of the bound
rate to the same approximation of the free rate, obtaining $|F|^2$ for their
approximate branching ratio. They quote $4.51\times10^{-11}$ with
Schr\"odinger wave functions. In \hydroff's variables their kinematics give
$\rho=\greubRho$ and $q=\greubQ$, for which the closed-form overlap gives
$|F(1s\to1s)|^2=$ \greubOurs. Their asymptotic estimate,
$256\alpha^8/v^8$ with $v=p_{\rm free}/m_\mu\simeq0.282$, gives
\greubEstimate. The independent closed-form calculation agrees with
\hydroff, but we could not reproduce their quoted numerical value.
This discrepancy appears to concern the numerical evaluation or an unstated
input convention; its origin has not been established.

\paragraph{Faber and co-workers}
For ground-state pionic hydrogen, Faber \emph{et al.}~\cite{Faber:2009}
quote an inverse partial width of 15.83~min for decay into bound muonic
hydrogen, corresponding to $\Gamma/\Gfree=$ \faberPrinted.
Their treatment retains the time and space components of the current with
large lepton spinor components. After their origin approximation, it gives
an effective factor \faberOperator\ multiplying the squared overlap,
close to our leading scalar factor $R=\RH$; our first-order momentum term
increases the scalar result by about 16\%.
The dominant difference is in the overlap approximation. Replacing the
muon wave function by its value at the origin retains the pion's cusp but
omits the muon's. For $s$ states at large momentum transfer the two slope
contributions are in the ratio $1:\rho^{-1}$, giving an asymptotic rate
ratio $(1+\rho^{-1})^2\simeq\faberCuspEstimate$; for $1s\to1s$ at our
physical momentum transfer the ratio is approximately \faberCusp.
Their exponential also uses $E_\nu$ rather than
$Q=E_\nu m_p/(m_p+m_\mu)$. This roughly 10\% change in momentum transfer
changes the squared $1s\to1s$ overlap by a factor \faberQeffect.
With exact overlaps, summed through $n_2=20$, we obtain
$\Gamma/\Gfree=$ \faberOursScalar\  for the scalar term and \faberOurs\ at
first order, corresponding to an inverse partial width of
\faberOursTau~min. These quantities are weak partial widths in the stated
Coulomb model, not total lifetimes including nuclear absorption.
Evaluating their Eq.~(24) with the reduced masses specified there and
current constants gives an inverse partial width of \faberFormulaTau~min,
rather than their tabulated value. Using unreduced masses $m_\pi$ and
$m_\mu$ in the Bohr radii and $E_\nu=m_\pi-m_\mu$ instead gives
\faberVariantTau~min. This is close to the table, but does not establish
which inputs were used in its evaluation.

\paragraph{An earlier estimate in a thesis}
Ref.~\cite{Anjum:2023} identifies $(14,10)$ as the most probable final state
from $(17,16)$ in pionic hydrogen, using $q=0.24$ in its Eq.~(4.54).
At $\rho=1.28$ and $q=0.24$, \hydroff\ reproduces that maximum,
\thesisPeak. However, in the length units used for the overlap, the
momentum transfer is $q=Qa_1=Q/(\mu_\pi\alpha)$ for hydrogen, with
$Q=E_\nu m_p/(m_p+m_\mu)$. It is therefore $q=\qHphys$ for the physical
kinematics, at which the $1s$ final state dominates, as in
Table~\ref{tab:decay}.

\subsection{Discussions}

These rates are exact for the model; however, the real pionic helium has a number of complications, which are out of the scope of the current paper and are left for future work. 
Above all, the hydrogen-like ion is a model system: in real pionic helium the electron's orbit is about as large as the pion's at $n\approx17$, no single effective charge describes the potential, and the overlaps for $(17,16)$ change by about $10^{12}$ between $Z=2$ and $Z=1$.
Radiative decay, $\pi\to\mu\nu\gamma$, is excluded, although the photon can absorb the recoil and could dominate a photon-inclusive yield.
The common kinematics for all channels changes the $1s$ channel by about 1\%, and could be removed with the same program.
Other corrections like higher order in the relativistic expansion, QED corrections, and finite nuclear size effects are also excluded from this work.

\section{Conclusion}
\label{sec:conclusion}

\hydroff\ evaluates hydrogenic bound--bound form factors with unequal Bohr radii for arbitrary states,
for any direction of the momentum transfer, together with the momentum, $r^k$ and $p^2$ form factors.
Exact rational sums remove the cancellation problem of the closed forms, and a final ball-arithmetic
step gives each value with a rigorous bound and proves exact zeros. Where double-precision programs
begin to fail, at $n\approx30$--40, the program is within a small factor of their speed; beyond them, it
continues to give guaranteed answers, to $n=300$ in seconds and, for single general transitions, to $n\approx1000$ in under an hour. In the decay of a bound pion into a bound muon it shows
that the muon ends predominantly in the $1s$ state, that the rate is controlled by the cusps of the wave
functions at the nucleus, and that approximating the overlap at the origin underestimates it severalfold.

\section*{Data and code availability}
The program, its manual, tests, examples, validation scripts and their results, and the drivers used for
the comparison with DIFOFA and MuMuPy are available at \url{https://github.com/czar-group/hydroff} under the MIT licence.
The scripts that produce every number, table and figure of this paper from those results are available from the authors on request. DIFOFA and MuMuPy are available from their publishers and are not redistributed.

\section*{Declaration of competing interest}
The authors declare that they have no known competing financial interests or personal relationships that could have appeared to influence the work reported in this paper.

\section*{Declaration of generative AI and AI-assisted technologies in the manuscript preparation process}
During the preparation of this work the authors used Claude Code (Anthropic) to write the program, run the
calculations and draft the manuscript, and OpenAI Codex to review them and to compute independent
references. After using these tools, the authors reviewed and edited the content as needed and take full
responsibility for the content of the publication.

\section*{Acknowledgements}
We thank Dr. Wen Chen, Rishap Lamichhane, Mohammad
Mubasher,  Syed Navid Reza, and Professor Zurab Silagadze for helpful discussions. This work was supported by the Natural Sciences and
Engineering Research Council of Canada (NSERC). This
research was enabled in part by support provided by Calcul
Québec (calculquebec.ca) and the Digital Research
Alliance of Canada (alliancecan.ca).

\appendix

\section{Derivations of the formalism}
\label{app:formalism}

This appendix derives Eqs.~\eqref{eq:expansion}--\eqref{eq:longitudinal} and gives the expansions of the
operator form factors in the form in which \hydroff\ evaluates them. A script, available from the authors on request, checks representative steps against quadrature, numerical differentiation or ${}_2F_1$, and compares the
expansions of \ref{app:operators}, assembled from the displayed formulas, with \hydroff's output. The
assembled form factors and identities are validated as described in Section~\ref{sec:validation}.

\subsection{The partial-wave expansion}
\label{app:partial}

With the addition theorem (DLMF 14.30.9~\cite{DLMF}), the Rayleigh expansion (DLMF 10.60.7) reads
\begin{equation}
e^{i\mathbf q\cdot\mathbf r}=4\pi\sum_{l=0}^\infty i^l j_l(qr)\sum_{\mu=-l}^{l}Y_{l\mu}(\hat{\mathbf q})\,Y^*_{l\mu}(\hat{\mathbf r}).
\label{eq:rayleigh}
\end{equation}
Inserted into Eq.~\eqref{eq:def}, it separates the angular and the radial integrals:
\begin{multline}
F(\mathbf q)=4\pi\sum_{l,\mu}i^l\,Y_{l\mu}(\hat{\mathbf q})
\int Y^*_{l_2m_2}(\hat{\mathbf r})\,Y^*_{l\mu}(\hat{\mathbf r})\,Y_{l_1m_1}(\hat{\mathbf r})\,\dd\Omega_r\\
\times\int_0^\infty r^2\,R_{n_2l_2}(r;\rho)\,R_{n_1l_1}(r;1)\,j_l(qr)\,\dd r.
\label{eq:separated}
\end{multline}
With $Y^*_{lm}=(-1)^mY_{l,-m}$ (DLMF 14.30.6), the angular integral is a Gaunt integral (DLMF 34.3.22),
\begin{equation}
\begin{split}
\int Y^*_{l_2m_2}Y^*_{l\mu}Y_{l_1m_1}\,\dd\Omega_r
&=(-1)^{m_2+\mu}\sqrt{\frac{(2l_1+1)(2l_2+1)(2l+1)}{4\pi}}\\
&\quad\times\begin{pmatrix}l_1&l_2&l\\0&0&0\end{pmatrix}\begin{pmatrix}l_1&l_2&l\\m_1&-m_2&-\mu\end{pmatrix}.
\end{split}
\label{eq:gaunt}
\end{equation}
The second 3j symbol vanishes unless $\mu=m_1-m_2=m$, so the phase is $(-1)^{m_2+m}=(-1)^{m_1}$; the first
vanishes unless $l\in L$. Hence $i^l$ times the angular integral is $b_l$, defined below
Eq.~\eqref{eq:expansion}. By the normalization of $R_{nl}$, the product of the two radial functions is
\begin{equation}
R_{n_1l_1}(r;1)\,R_{n_2l_2}(r;\rho)=\frac{N}{4\pi}\,r^{l_1+l_2}e^{-\delta r}\,
L^{(2l_1+1)}_{n_1-l_1-1}\Big(\frac{2r}{n_1}\Big)\,L^{(2l_2+1)}_{n_2-l_2-1}\Big(\frac{2r}{\rho n_2}\Big),
\label{eq:radialproduct}
\end{equation}
so the radial integral in Eq.~\eqref{eq:separated} is $NI_l/(4\pi)$, and Eq.~\eqref{eq:expansion} follows.
For $\mathbf q$ along the quantization axis, $Y_{lm}(0,\varphi)=\delta_{m0}\sqrt{(2l+1)/4\pi}$ gives
$F_{\rm aligned}$.

\subsection{The moments and their recurrence}
\label{app:moments}

For $s=-1$, the Laplace transform of a Bessel function (GR 6.623.1~\cite{GR:2015}), with
$j_l(x)=\sqrt{\pi/2x}\,J_{l+1/2}(x)$, gives
\begin{equation}
J_{l,-1}=\int_0^\infty r^{l+1}e^{-\delta r}j_l(qr)\,\dd r=\frac{2^l\,l!\,q^l}{(\delta^2+q^2)^{l+1}}.
\label{eq:jminus1}
\end{equation}
Since $-\partial_\delta$ multiplies the integrand by $r$, the other moments are derivatives of this one:
\begin{equation}
J_{l,s}=\Big(-\frac{\partial}{\partial\delta}\Big)^{s+1}J_{l,-1}
=2^l\,l!\,q^l\Big(-\frac{\partial}{\partial\delta}\Big)^{s+1}\big(\delta^2+q^2\big)^{-(l+1)}.
\label{eq:jderivative}
\end{equation}
These derivatives follow from the generating function of the Gegenbauer polynomials (DLMF 18.12.4). With
$\mathcal R=\sqrt{z^2+q^2}$, it gives the first line below, and comparing it with the Taylor series in $h$
gives the second:
\begin{align}
\big((z-h)^2+q^2\big)^{-\lambda}&=\sum_{n=0}^\infty C^{(\lambda)}_n\Big(\frac z{\mathcal R}\Big)\frac{h^n}{\mathcal R^{n+2\lambda}},\\
\Big(-\frac{\partial}{\partial z}\Big)^n\big(z^2+q^2\big)^{-\lambda}&=n!\,\frac{C^{(\lambda)}_n(z/\mathcal R)}{\mathcal R^{n+2\lambda}}.
\end{align}
With $\lambda=l+1$, $n=s+1$, $z=\delta$ and $t=\delta/\mathcal R=(1+u)^{-1/2}$, where $u=q^2/\delta^2$,
\begin{equation}
J_{l,s}=\frac{2^l\,l!\,(s+1)!\,q^l}{\delta^{2l+s+3}}\;t^{2l+s+3}\,C^{(l+1)}_{s+1}(t).
\label{eq:jgegenbauer}
\end{equation}
Since $C^{(\lambda)}_n(1)=(2\lambda)_n/n!$, where
$(x)_n=x(x+1)\cdots(x+n-1)$ is the Pochhammer symbol, this is Eq.~\eqref{eq:moments} with
\begin{equation}
H_{l,s}(u)=\frac{t^{2l+s+3}\,C^{(l+1)}_{s+1}(t)}{C^{(l+1)}_{s+1}(1)},\qquad t=(1+u)^{-1/2}.
\label{eq:hgegenbauer}
\end{equation}
Evaluating the same integral with GR 6.621.1 identifies $H_{l,s}$ with the ${}_2F_1$ given after
Eq.~\eqref{eq:moments}. Since $C^{(l+1)}_{s+1}(t)$ contains only the powers $t^{s+1-2k}$, $H_{l,s}$ is a
polynomial in $t^2=1/(1+u)$, rational for rational $u$.

With $\lambda=l+1$ and $n=s+1$, the three-term recurrence of the Gegenbauer polynomials (DLMF 18.9.1)
reads
\begin{equation}
(s+2)\,C^{(l+1)}_{s+2}(t)=2(s+l+2)\,t\,C^{(l+1)}_{s+1}(t)-(s+2l+2)\,C^{(l+1)}_{s}(t).
\end{equation}
Substituting Eq.~\eqref{eq:hgegenbauer} for each polynomial and using
\begin{equation}
\frac{C^{(l+1)}_{s+2}(1)}{C^{(l+1)}_{s+1}(1)}=\frac{s+2l+3}{s+2},\qquad
\frac{C^{(l+1)}_{s}(1)}{C^{(l+1)}_{s+1}(1)}=\frac{s+1}{s+2l+2}
\end{equation}
gives
\begin{equation}
(s+2l+3)\,H_{l,s+1}=t^2\big[2(s+l+2)\,H_{l,s}-(s+1)\,H_{l,s-1}\big],
\end{equation}
which is Eq.~\eqref{eq:recurrence}. Its starting values $H_{l,-1}$ and $H_{l,0}$ follow from
$C^{(\lambda)}_0=1$ and $C^{(\lambda)}_1(t)=2\lambda t$.

\subsection{Operator form factors}
\label{app:operators}

We write the radial functions of the two states with their Laguerre polynomials $P_1$ and $P_2$ as
\begin{equation}
\begin{aligned}
R_{n_1l_1}(r;1)&=A_1\,r^{l_1}e^{-r/n_1}P_1(r),&\qquad P_1(r)&=L^{(2l_1+1)}_{n_1-l_1-1}(2r/n_1),\\
R_{n_2l_2}(r;\rho)&=A_2\,r^{l_2}e^{-r/(\rho n_2)}P_2(r),&\qquad P_2(r)&=L^{(2l_2+1)}_{n_2-l_2-1}\big(2r/(\rho n_2)\big).
\end{aligned}
\end{equation}
Then $4\pi A_1A_2=N$ by Eq.~\eqref{eq:radialproduct}, and $P_1P_2=\sum_jc_jr^j$ by Eq.~\eqref{eq:cj}. Where
its arguments must be shown, we write $b_l(l_1,m_1;l_2,m_2)$ for $b_l$ as defined below
Eq.~\eqref{eq:expansion}.

\paragraph{Momentum} In spherical components, $\nabla_{\pm1}=\mp(\partial_x\pm i\partial_y)/\sqrt2$ and
$\nabla_0=\partial_z$, the gradient of a radial function times a spherical harmonic
is~\cite{Varshalovich:1988}
\begin{equation}
\nabla_\mu\big[R\,Y_{lm}\big]=\sum_\pm g_\pm(l,m,\mu)\,\big(D_\pm R\big)\,Y_{l\pm1,m+\mu},
\label{eq:gradient}
\end{equation}
with the coefficients
\begin{equation}
\begin{aligned}
g_+(l,m,\mu)&=\sqrt{\frac{l+1}{2l+3}}\,\langle l\,m\,1\,\mu|l+1,m+\mu\rangle,\\
g_-(l,m,\mu)&=-\sqrt{\frac{l}{2l-1}}\,\langle l\,m\,1\,\mu|l-1,m+\mu\rangle.
\end{aligned}
\label{eq:gpm}
\end{equation}
The radial factors $D_\pm R$ are defined by the first equalities below; for $R=r^le^{-\kappa r}P(r)$ with a
polynomial $P$, they are again polynomials times the same exponential:
\begin{equation}
\begin{aligned}
D_+R&=R'-\frac lr\,R=r^le^{-\kappa r}\big(P'-\kappa P\big),\\
D_-R&=R'+\frac{l+1}r\,R=r^{l-1}e^{-\kappa r}\big[(2l+1)P+r\big(P'-\kappa P\big)\big].
\end{aligned}
\label{eq:dpm}
\end{equation}
For the initial state, $\kappa=1/n_1$ and $P=P_1=\sum_i\lambda_ir^i$, with the coefficients
$\lambda_i=\lambda_i(n_1,l_1,2/n_1)$ of Eq.~\eqref{eq:cj}. This gives the polynomials
\begin{equation}
\begin{aligned}
P_+&=P_1'-\frac{P_1}{n_1}=\sum_i\Big[(i+1)\lambda_{i+1}-\frac{\lambda_i}{n_1}\Big]r^i,\\
P_-&=(2l_1+1)P_1+r\Big(P_1'-\frac{P_1}{n_1}\Big)=\sum_i\Big[(2l_1+1+i)\lambda_i-\frac{\lambda_{i-1}}{n_1}\Big]r^i.
\end{aligned}
\label{eq:ppm}
\end{equation}
The coefficients $\lambda_i$ vanish for $i<0$ and $i>k_1$, so $P_+$ has degree $k_1$ and $P_-$ degree
$k_1+1$; the highest coefficient of $P_-$, $-\lambda_{k_1}/n_1$, must be kept (for $2p$, $P_-=3-r/2$). We
write $P_\pm P_2=\sum_jc^\pm_jr^j$. Each term of
$G_\mu=-i\int\phi^*_f\,e^{i\mathbf q\cdot\mathbf r}\,\nabla_\mu\phi_i\,\dd^3r$ is then a scalar overlap of the
kind treated in \ref{app:partial}, with $(l_1,m_1)$ replaced by $(l_1\pm1,m_1+\mu)$, $P_1$ by $P_\pm$, and
one power of $r$ fewer in the $l_1-1$ term:
\begin{multline}
G_\mu=-i\sum_\pm g_\pm(l_1,m_1,\mu)\\
\times\sum_l N\,b_l(l_1\pm1,m_1+\mu;l_2,m_2)\,I^\pm_l\,Y_{l,m+\mu}(\hat{\mathbf q}),
\label{eq:gmu}
\end{multline}
where $N$ keeps the normalization of the original states, the $l_1-1$ term is absent for $l_1=0$, $l$ runs
over $|l_1\pm1-l_2|,\dots,l_1\pm1+l_2$ in steps of two, with $l\ge|m+\mu|$, and
\begin{equation}
\begin{aligned}
I^+_l&=\int_0^\infty r^{2+l_1+l_2}e^{-\delta r}P_+P_2\,j_l(qr)\,\dd r=\sum_jc^+_jJ_{l,s_0+j},\\
I^-_l&=\int_0^\infty r^{1+l_1+l_2}e^{-\delta r}P_-P_2\,j_l(qr)\,\dd r=\sum_jc^-_jJ_{l,s_0-1+j},
\end{aligned}
\label{eq:ipm}
\end{equation}
with $s_0=l_1+l_2-l$. The lowest moment index, $s=-1$, occurs in $I^+_l$ at $l=l_1+l_2+1$, where
Eq.~\eqref{eq:jminus1} applies; $I^-_l$ needs only $s\ge0$.

\paragraph{Momentum acting on the final state} \hydroff\ evaluates $\mathbf G_{\rm final}$ in the same way,
by differentiating the final state. Integrating by parts gives the first line below, and
Eq.~\eqref{eq:gradient} with $Y^*_{lm}=(-1)^mY_{l,-m}$ gives the second:
\begin{align}
G_{{\rm final},\mu}&=i\int\big(\nabla_\mu\phi^*_f\big)\,e^{i\mathbf q\cdot\mathbf r}\,\phi_i\,\dd^3r,\\
\nabla_\mu\phi^*_f&=(-1)^\mu\sum_\pm g_\pm(l_2,-m_2,\mu)\,\big(D_\pm R_{n_2l_2}\big)\,Y^*_{l_2\pm1,m_2-\mu}.
\end{align}
Hence
\begin{multline}
G_{{\rm final},\mu}=i(-1)^\mu\sum_\pm g_\pm(l_2,-m_2,\mu)\\
\times\sum_l N\,b_l(l_1,m_1;l_2\pm1,m_2-\mu)\,\tilde I^\pm_l\,Y_{l,m+\mu}(\hat{\mathbf q}),
\label{eq:gfinal}
\end{multline}
where the $l_2-1$ term is absent for $l_2=0$ and $l$ runs over $|l_1-l_2\mp1|,\dots,l_1+l_2\pm1$ in steps of
two, with $l\ge|m+\mu|$. The integrals
$\tilde I^\pm_l$ are those of Eq.~\eqref{eq:ipm} with $P_\pm P_2$ replaced by $P_1\tilde P_\pm$, where
\begin{equation}
\tilde P_+=P_2'-\frac{P_2}{\rho n_2},\qquad
\tilde P_-=(2l_2+1)P_2+r\Big(P_2'-\frac{P_2}{\rho n_2}\Big).
\end{equation}
The identity $\mathbf G_{\rm final}=\mathbf G+\mathbf qF$, derived below, therefore checks the two
evaluations against each other; it holds with zero exact difference (Section~\ref{sec:validation}).

\paragraph{Longitudinal projection} With $G_\mu=\sum_lG_{\mu,l}\,Y_{l,m+\mu}(\hat{\mathbf q})$ from
Eq.~\eqref{eq:gmu}, the projection is
\begin{equation}
\hat{\mathbf q}\cdot\mathbf G=\sum_\mu(-1)^\mu\hat q_{-\mu}G_\mu,\qquad
\hat q_\nu=\sqrt{\frac{4\pi}{3}}\,Y_{1\nu}(\hat{\mathbf q}).
\end{equation}
The product formula for spherical harmonics (DLMF 34.3.20), with $Y^*_{\Lambda,-m}=(-1)^mY_{\Lambda m}$,
reduces each product $Y_{1,-\mu}Y_{l,m+\mu}$ to harmonics $Y_{\Lambda m}$ with $\Lambda=l\pm1$, so
\begin{multline}
\hat{\mathbf q}\cdot\mathbf G=\sum_{\Lambda\ge|m|}Y_{\Lambda m}(\hat{\mathbf q})\sum_{\mu,l}(-1)^{\mu+m}\sqrt{(2l+1)(2\Lambda+1)}\\
\times\begin{pmatrix}1&l&\Lambda\\0&0&0\end{pmatrix}\begin{pmatrix}1&l&\Lambda\\-\mu&m+\mu&-m\end{pmatrix}G_{\mu,l}.
\label{eq:qdotg}
\end{multline}

\paragraph{Radial powers} The factor $r^k$ shifts the power of $r$ in the radial integral by $k$, so $W_k$ has
the expansion~\eqref{eq:expansion} of $F$, in units of $a_1^k$, with $I_l$ replaced by
\begin{equation}
I^{(k)}_l=\int_0^\infty r^{2+l_1+l_2+k}\,e^{-\delta r}\,P_1P_2\,j_l(qr)\,\dd r=\sum_j c_j\,J_{l,\,s_0+k+j},
\label{eq:wk}
\end{equation}
so $W_0=F$. Since $s_0=l_1+l_2-l\ge0$, an integer $k\ge-1$ needs only moments with $s\ge-1$. For $k=-2$
the moment $J_{0,-2}=\arctan(q/\delta)/q$ is not rational, which is why $r^{-2}$ is not provided.

\paragraph{Kinetic form factors} In units of $a_1$ and $\hbar/a_1$, the Schr\"odinger equations of the two
states read
\begin{equation}
p^2\phi_i=\Big(-\frac1{n_1^2}+\frac2r\Big)\phi_i,\qquad
p^2\phi_f=\Big(-\frac1{(\rho n_2)^2}+\frac2{\rho r}\Big)\phi_f.
\end{equation}
With $p^2$ acting on $\phi_i$ in $T$ and, by hermiticity, on $\phi_f$ in $T_{\rm final}$, they give
\begin{align}
T&=-\frac{F}{n_1^2}+2W_{-1}=\sum_lN\,b_l\Big(-\frac{I_l}{n_1^2}+2I^{(-1)}_l\Big)Y_{lm}(\hat{\mathbf q}),
\label{eq:kinetic}\\
T_{\rm final}&=-\frac{F}{(\rho n_2)^2}+\frac2\rho\,W_{-1}
=\sum_lN\,b_l\Big(-\frac{I_l}{(\rho n_2)^2}+\frac2\rho\,I^{(-1)}_l\Big)Y_{lm}(\hat{\mathbf q}).
\label{eq:kineticfinal}
\end{align}

\paragraph{Identities} Since $\mathbf p\,e^{i\mathbf q\cdot\mathbf r}=e^{i\mathbf q\cdot\mathbf r}(\mathbf p+\mathbf q)$,
\begin{equation}
\mathbf G_{\rm final}=\mathbf G+\mathbf qF,\qquad T_{\rm final}=T+2\mathbf q\cdot\mathbf G+q^2F.
\end{equation}
Equating the second relation with the difference of Eqs.~\eqref{eq:kineticfinal} and~\eqref{eq:kinetic}
gives
\begin{equation}
2q\,\hat{\mathbf q}\cdot\mathbf G+q^2F=\Big(\frac1{n_1^2}-\frac1{(\rho n_2)^2}\Big)F+2\Big(\frac1\rho-1\Big)W_{-1},
\end{equation}
which is Eq.~\eqref{eq:longitudinal} for $q>0$.

\section{The decay rate to first order}
\label{app:decay}

We use $\hbar=c=1$, write $P=E_\nu$ for the neutrino's momentum in the rest frame of the initial atom, and $\mathbf n$ for the neutrino direction, and define, with the
dimensional relative coordinate $\mathbf r$,
\begin{equation}
U=e^{-iQ\,\mathbf n\cdot\mathbf r},
\end{equation}
so that $\langle f|U|i\rangle$ is $F$ at $\hat{\mathbf q}=-\mathbf n$. With $g=G_FV_{ud}f_\pi/\sqrt2$, the free
width is
\begin{equation}
\Gfree=\frac{|g|^2m_\mu^2p_{\rm free}^2}{\pi m_\pi},\qquad p_{\rm free}=\frac{m_\pi^2-m_\mu^2}{2m_\pi}.
\end{equation}

\paragraph{Operator} Integrating by parts and using the bound muon's Dirac equation, with the Coulomb field
inside $D_\alpha$, gives, up to a phase and a total derivative,
\begin{equation}
g\,(D_\alpha\phi_\pi)\,\bar\mu\gamma^\alpha(1-\gamma_5)\nu\simeq g\,m_\mu\,\phi_\pi\,\bar\mu(1-\gamma_5)\nu.
\end{equation}
For a free muon this is the step that produces the helicity suppression.

\paragraph{Spinor expansion} To first order in $p/m_\mu$, the lower components of the bound muon's spinor
are $\boldsymbol\sigma\cdot(-i\nabla)/(2m_\mu)$ times the upper ones, with the physical muon mass. The
amplitude becomes the Pauli kernel
\begin{equation}
h_{if}=g\,m_\mu\sqrt{2P/m_\pi}\;\chi^\dagger\Big[F+\frac{\boldsymbol\sigma\cdot\mathbf K_\mu}{2m_\mu}\Big]\eta,
\end{equation}
where $\eta\eta^\dagger=(1-\boldsymbol\sigma\cdot\mathbf n)/2$ for the antineutrino and $\mathbf K_\mu$ is the
overlap of the muon's laboratory momentum. It follows from the overlaps of the relative momentum, with the
gradient acting on the pion or on the muon,
\begin{equation}
\begin{aligned}
\mathbf D_\pi&=\int\dd^3r\,\phi_f^*\,U\,(-i\nabla\phi_i)=s\,\mathbf G,\\
\mathbf D_f&=\int\dd^3r\,(-i\nabla\phi_f)^*\,U\,\phi_i=s\,\mathbf G_{\rm final},
\end{aligned}
\end{equation}
where $s=\hbar/a_1$ is the unit of the form factors, taken at $\hat{\mathbf q}=-\mathbf n$. Since
$\mathbf D_\pi-\mathbf D_f=Q\,\mathbf n\,F$, only one of them is independent, and
\begin{equation}
\mathbf K_\mu=\mathbf D_f-(P-Q)\,\mathbf n\,F=\mathbf D_\pi-P\,\mathbf n\,F,
\end{equation}
where $(P-Q)\,\mathbf n=(m_\mu/M_f)\,P\,\mathbf n$ is the muon's share of the final atom's recoil.

\paragraph{Rate} Squaring, summing the spins and keeping first order gives
\begin{equation}
\frac{\Gamma_{if}}{\Gfree}=R\Big[\langle|F|^2\rangle-\frac1{m_\mu}\big\langle{\rm Re}(F^*\mathbf n\cdot\mathbf K_\mu)\big\rangle\Big]+O(p^2/m_\mu^2),
\end{equation}
where the atomic two-body phase space with the recoil Jacobian $J$ gives
\begin{equation}
R=J\Big(\frac{P}{p_{\rm free}}\Big)^2,\qquad J=\frac{M_i-P}{M_i}.
\end{equation}
With $\mathbf n\cdot\mathbf K_\mu=\mathbf n\cdot\mathbf D_\pi-PF$ and
$\mathbf n\cdot\mathbf D_\pi=-s\,\hat{\mathbf q}\cdot\mathbf G$, since $\hat{\mathbf q}=-\mathbf n$,
\begin{equation}
\frac{\Gamma_{if}}{\Gfree}=R\Big[\Big(1+\frac{P}{m_\mu}\Big)\langle|F|^2\rangle
+\frac{s}{m_\mu}\big\langle{\rm Re}(F^*\hat{\mathbf q}\cdot\mathbf G)\big\rangle\Big]+O(p^2/m_\mu^2),
\end{equation}
and the sums over $m_2$ give Eq.~\eqref{eq:rate}. The static prescription $p_\pi=(m_\pi,\mathbf 0)$ with a
two-component muon would give $R(m_\pi/m_\mu)^2\langle|F|^2\rangle$ instead, 1.745 times the scalar rate
$R\langle|F|^2\rangle$; its ratio to the first-order rate depends on the channel. Applied to free decay,
the same kernel overestimates the known width by 37\%.

\bibliographystyle{elsarticle-num}
\bibliography{references}

\end{document}